\documentclass[letter]{aa}
\usepackage{graphicx}
\usepackage{txfonts}
\newcommand{\kms}{km\,s$^{-1}$}
\newcommand{\nodata}{\ldots}
\makeatletter\newcommand{\figcap}{\def\@captype{figure}\caption}\makeatother
\renewcommand{\linenumbers}{}   %
\begin{document}
\title{First mid-infrared detection of OH$^+$ rotational emission: JWST/MIRI observations of highly excited OH$^+$ and OH in the Crab Nebula}
\titlerunning{OH$^+$ and OH in the Crab Nebula}
\author{David A. Neufeld\inst{1}\corrauth{neufeld@jhu.edu} \and Arshia M. Jacob\inst{2}\fnmsep\inst{3}\fnmsep\inst{4}}
\authorrunning{Neufeld \& Jacob}
\institute{William H. Miller III Dept. of Physics and Astronomy, Johns Hopkins University, 3400 N. Charles St.,
Baltimore, MD 21218, USA
\and I. Physikalisches Institut, Universit\"at zu K\"oln, Z\"ulpicher Str. 77, 50937 K\"oln, Germany
\and Max-Planck-Institut f\"ur Radioastronomie, Auf dem H\"ugel 69, 53121 Bonn, Germany
\and Cluster of Excellence ``Our Dynamic Universe'' (DYNAVERSE)}
\date{Received 15 November 2026}
\abstract{We report the detection of pure rotational emissions from OH$^+$ and OH in archival JWST/MIRI spectra of a dense molecular
knot in the Crab Nebula, a region exposed to the intense synchrotron radiation of the pulsar wind nebula. OH$^+$ is detected in seven
transitions from upper levels $N = 14$--22 ($E_{\rm u}/k$ up to $11\,300$\,K), the first detection of this ion at mid-infrared
wavelengths, and OH in levels up to $N = 29$ ($E_{\rm u}/k = 22\,600$\,K), the first detection of OH in the Crab Nebula. Both species
emit at the velocity of the H$_2$ in the knot. Because the critical densities of the observed transitions exceed $10^{10}$\,cm$^{-3}$, each photon marks one excitation,
so the line intensities directly measure the rates at which the high rotational levels are populated: $\sim 10^9$\,cm$^{-2}$\,s$^{-1}$
for each species, distributed over the levels approximately as Boltzmann distributions at 2600--4900\,K. The two OH
$\Lambda$-doublet components have comparable intensities, so unlike in the protostars and disks observed with MIRI, the excited OH
is not produced mainly by H$_2$O photodissociation. Because each OH$^+$ ion
requires one ionization, the emission also bounds the ionization rate: if the OH$^+$ forms in situ and each ion is excited at most a
few times, the ionization rate in the warm molecular gas is at least $\sim 10^{-10}$\,s$^{-1}$ per H$_2$, or
$\gtrsim (1.5$--$6)\times10^{-10}$\,s$^{-1}$ if the fitted level distributions are extrapolated to all levels.}
\maketitle
\section{Introduction} \label{sec:intro}

The filaments of the Crab Nebula, formed as the pulsar wind nebula interacts with and sweeps up the supernova ejecta \citep{Hester2008}, contain dense
molecular knots that were first identified through their near-infrared H$_2$ emission \citep{Graham1990,Loh2010,Loh2011,Loh2012}.
These knots are exposed to the intense synchrotron radiation of the nebula, and models of their H$_2$ emission require an additional heat source, such as energetic particles with ionization rates
$\sim 10^5$ times the interstellar value \citep{Richardson2013}. This combination of dense molecular gas and extreme irradiation makes the knots an unusual laboratory for molecular
chemistry. The molecular inventory of the filaments includes $^{36}$ArH$^+$ and OH$^+$, detected
with Herschel in their lowest rotational transitions \citep{Barlow2013}, with abundances attributed to the high ionization rate
\citep{Priestley2017}, as well as CO, HCO$^+$, SiO and SO, subsequently detected with ALMA \citep{Wootten2022}.

The Medium Resolution Spectrometer (MRS) of the Mid-Infrared Instrument (MIRI) on JWST \citep{Argyriou2023} gives access to the rotational spectra of light hydrides
from highly excited levels. It has revealed emission from OH produced by the photodissociation of H$_2$O, in levels up to
$N \approx 45$, in protostars, outflows and irradiated protoplanetary disks \citep{Caratti2024,Zannese2024,Neufeld2024}.  Furthermore, in the HH 168
molecular shock, the forbidden rotational spectrum of
H$_3^+$ was detected for the first time \citep{Neufeld2026b}. These observations show the potential of MIRI to probe
the excitation and chemistry of light hydrides through their highly excited rotational emission. Here we report the detection of OH$^+$ and OH rotational emission from
highly excited levels in archival MIRI spectra of a molecular knot in the Crab Nebula.

\section{Observations and data analysis} \label{sec:obs}

We used the public MIRI/MRS observations from program GO 1714 (PI T.~Temim; \citealt{Temim2024}), obtained on 2023 March 17, which cover two filament
fields and a dedicated background position in all four channels and three sub-bands (4.9--27.9\,$\mu$m). We used the
master-background-subtracted spectral cubes from the Mikulski Archive for Space Telescopes, processed with version 3.0.0 of the
JWST pipeline (Calibration Reference Data System context {\tt jwst\_1584.pmap}). We analyzed the field ``CRAB-NEBULA-FIL2'', which contains knot 1 of
\citet{Loh2011}. In H$_2$ the knot consists of two condensations separated by $\approx 2\farcs2$, which we refer to as H2W and H2E (Fig.~\ref{fig:maps}),
with H$_2$ velocities $v_{\rm LSR} = +105$ and $+187$\,\kms; we extracted spectra in circular apertures of radius $0\farcs7$
centered on each. At the distance of 2\,kpc \citep{Hester2008}, $1''$ corresponds to 0.0097\,pc (2000\,au).

Line fluxes were obtained by fitting Gaussian profiles above local baselines, centered at the H$_2$ velocity of each aperture and
with widths set by the instrumental resolution and the intrinsic width of the H$_2$ S(7) line. The OH$^+$ fine-structure triplets are
partially resolved and were each fitted as a single template with component strengths $\propto g_{\rm u}A$ (upper-level degeneracy times Einstein $A$ coefficient); the four fine-structure and $\Lambda$-doublet components of each OH transition were fitted
with independent amplitudes. Uncertainties were calibrated with fits at line-free positions in the same spectra. Known instrumental
artifacts, in particular persistence features at wavelengths corresponding to bright lines in adjacent sub-bands \citep[see][]{Temim2024}, were masked.
The treatment of blended transitions is described in Appendix~\ref{app:fluxes}, and the line lists used in Table~\ref{tab:fluxes}.

\section{Results} \label{sec:results}

\subsection{Detection of OH$^+$ and OH}

\begin{figure*}
\centering\includegraphics[width=0.65\hsize]{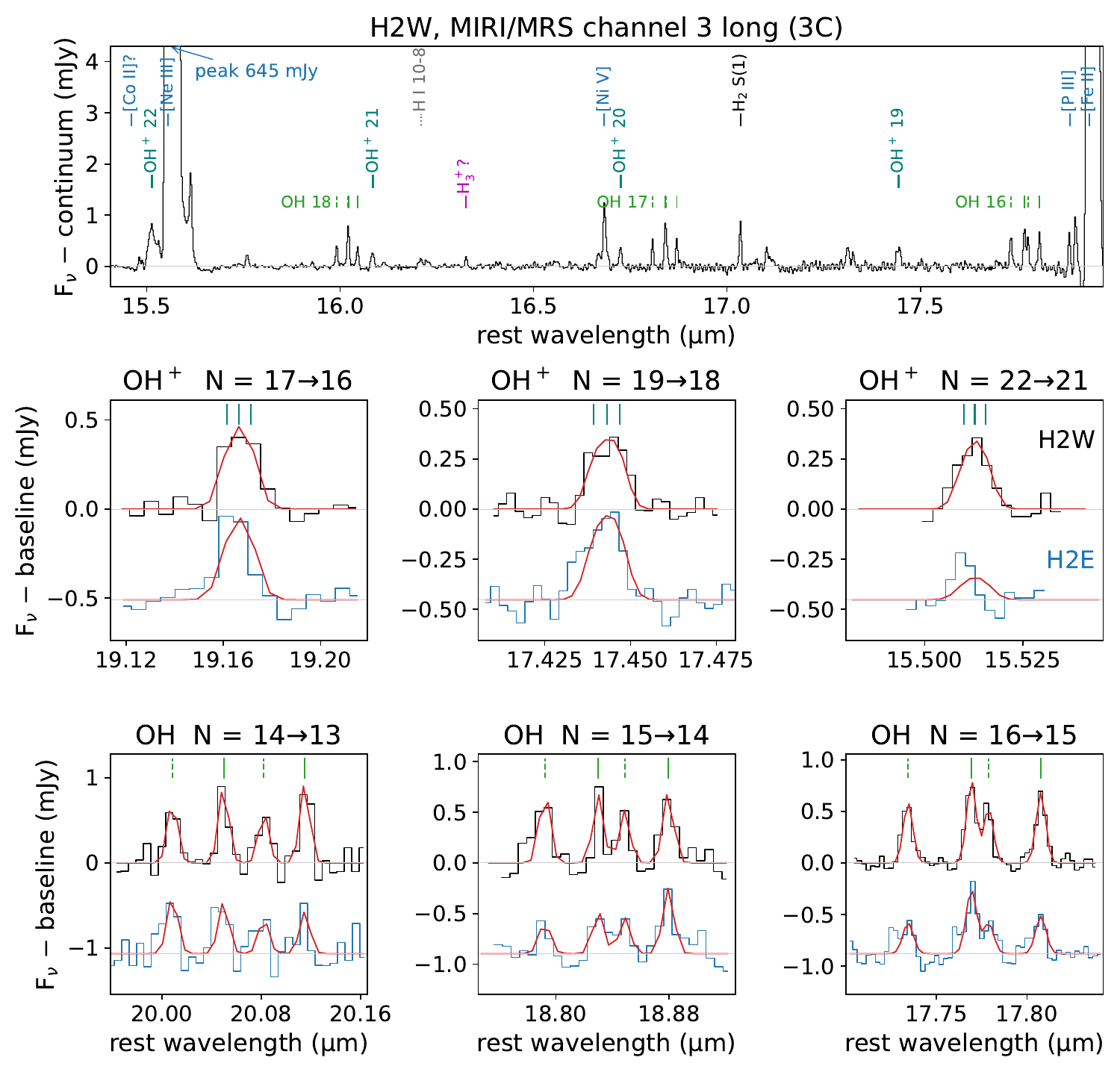}
\caption{Top: the MIRI/MRS channel 3 long (3C) spectrum of H2W in the rest frame of its H$_2$ emission, with a running-median
continuum removed, showing the OH$^+$ (teal) and OH (green) transitions (labeled by $N_{\rm u}$), the candidate H$_3^+$ 16.325\,$\mu$m line (magenta) \citep{Neufeld2026b}, H$_2$ S(1), and
fine-structure (blue; including [Ni\,{\sc v}] 16.670\,$\mu$m) and H\,{\sc i} (gray) lines (question marks denote tentative identifications), the latter two marked at the velocities of the ionized
gas ($+120$\,\kms; $+340$\,\kms\ for [Ni\,{\sc v}]). [Ne\,{\sc iii}] 15.555\,$\mu$m extends off scale. Below: MIRI/MRS spectra of H2W (black) and H2E (blue, offset) around three OH$^+$ transitions (middle row; $N_{\rm u} = {}$17, 19 and 22)
and three OH transitions (bottom row; $N_{\rm u} = 14$--16), in rest wavelength at the H$_2$ velocity of each aperture, with local baselines
subtracted; pixels masked because of other lines are not shown. Red: fitted profiles. Ticks mark the OH$^+$ fine-structure components (teal) and the OH fine-structure and $\Lambda$-doublet
components (green; solid and dashed for the symmetric and antisymmetric $\Lambda$-doublet states).}
\label{fig:spectra}
\end{figure*}

Figure~\ref{fig:spectra} shows examples of the detected lines, and Table~\ref{tab:fluxes} lists the fluxes. OH$^+$ is detected in
seven transitions between $N = 14 \to 13$ and $22 \to 21$; the $N = 18 \to 17$ transition is inaccessible because of a
blend with [Ni\,{\sc ii}], and $N = 15 \to 14$ is blended with OH $N = 13 \to 12$.
In H2W, the unblended $N_{\rm u} = 17$, 19, 21 and 22 lines are detected at 6.5--$8.9\sigma$, and $N_{\rm u} = 14$ and 16 at
$\approx 4\sigma$ (integrated line flux divided by its 1$\sigma$ uncertainty; Table~\ref{tab:fluxes}); in H2E the detections are less significant, the strongest being $N = 19 \to 18$ at $6.1\sigma$. The lines
appear at the H$_2$ velocity of each aperture. These are the first detections of OH$^+$ at mid-infrared wavelengths; previous
detections of OH$^+$ rotational emission, in the Crab Nebula \citep{Barlow2013} and in other sources, were in the $N = 1 \to 0$
and $2 \to 1$ transitions at far-infrared and submillimeter wavelengths \citep[e.g.,][]{Aleman2014}. OH$^+$ is detected securely in no other public MIRI/MRS spectrum searched (Appendix~\ref{app:fluxes}). OH is detected, for the first time in the Crab Nebula, in transitions from $N_{\rm u} = 12$ to 29 in H2W
and from 12 to 21 in H2E, with all four components of each transition at the H$_2$ velocity. The two $\Lambda$-doublet components of
each fine-structure transition have comparable intensities: the intensity ratio of the antisymmetric ($A''$) to the symmetric ($A'$) component is $\approx 0.6$--1.0 at all $N$ in H2W, with larger uncertainties in H2E.

Figure~\ref{fig:maps} shows maps of the H$_2$ S(1) and S(5), OH $N = 18 \to 17$ and OH$^+$ $N = 19 \to 18$ emission, together with
[Ne\,{\sc iii}] and [Fe\,{\sc ii}]. The H$_2$ is concentrated in the two condensations, with H2E being the brighter in S(1). OH is brightest in
H2W. The OH$^+$ emission covers both condensations and the region between them, and extends from there toward the ionized gas traced by
[Ne\,{\sc iii}] and [Fe\,{\sc ii}].

\subsection{H$_2$} \label{sec:h2}

Two-component non-LTE fits to the H$_2$ S(1)--S(8) lines (Appendix~\ref{app:h2}; Fig.~\ref{fig:h2}) give, for
$n({\rm H_2}) = 10^5$--$10^6$\,cm$^{-3}$, a cool component at 960--1080\,K and a warm component at 2300--2900\,K that contains
23--32\% of the total H$_2$ column density, $1.8\times10^{18}$ (H2W) or $2.2\times10^{18}$\,cm$^{-2}$ (H2E), with $A_V = 2.5$--3.3.

\subsection{Photon intensities} \label{sec:photon}

The OH$^+$ and OH levels observed here have spontaneous radiative decay rates of $\sim 30$--300\,s$^{-1}$ (for OH$^+$, with the
dipole moment of 2.32\,D computed by \citealt{Werner1983}; see also \citealt{GomezCarrasco2014}; for OH, from \citealt{Brooke2016}), so their critical
densities for collisions with H$_2$ and H exceed $10^{10}$\,cm$^{-3}$, many orders of magnitude above the density of the H$_2$-emitting gas. Each molecule that is
excited to a level $N$ or above therefore emits one photon in the $N \to N-1$ transition on its way down the rotational ladder, and
the integrated photon number intensity, $I/h\nu$ (hereafter photon intensity), of that transition, summed over its components, measures the rate at which molecules are excited to levels
$\ge N$. Figure~\ref{fig:excitation} shows these photon intensities. The rate of excitation of OH$^+$ into levels $N \ge 14$ is
$4\pi I/h\nu = 6.4\times10^8$ (H2W) and $4.8\times10^8$\,cm$^{-2}$\,s$^{-1}$ (H2E), and that of OH into levels $N \ge 12$ is
$1.5\times10^9$ (H2W) and $1.6\times10^9$\,cm$^{-2}$\,s$^{-1}$ (H2E) (not corrected for extinction, which would raise these values by
$\approx 20\%$ for the fitted $A_V$). At each unblended $N$ from 14 to 22, the OH$^+$ and OH photon intensities agree to within a factor of
$\approx 2.5$ in H2W and 2 in H2E. Extinction has little effect on the fitted temperatures and ratios (Appendix~\ref{app:photon}).

The photon intensities are approximately reproduced by a radiative cascade fed at rates that follow a Boltzmann distribution
over the rotational levels, $P(N) \propto \sum_i g_i \exp(-E_i/kT_{\rm f})$, where the sum is over the sublevels $i$ of $N$ and
$P(N)$ is the rate at which molecules enter the cascade at level $N$ (not the level population; Fig.~\ref{fig:excitation}). The best-fit
temperatures are $T_{\rm f} = 4600^{+1900}_{-1000}$\,K (H2W) and $2600^{+400}_{-300}$\,K (H2E) for OH$^+$, and $4900^{+800}_{-700}$\,K
(H2W) and $2800^{+300}_{-250}$\,K (H2E) for OH (rotational diagrams: Appendix~\ref{app:photon}). In H2E both species are fitted well; in H2W the OH fit deviates significantly from the data ($\chi^2 = 33$ for 10 degrees of freedom) and the OH$^+$ fit
marginally ($\chi^2 = 15$ for 7), with the photon intensities at $N = 12$--14 lying
systematically above the fit (and OH $N = 26$ and 29 also above it, but the partially blended OH$^+$ $N = 15$ below it), which suggests either an additional component at low $N$ or a distribution that is
not of Boltzmann form (see also Appendix~\ref{app:fluxes}).

\section{Discussion} \label{sec:discussion}

Because of the high critical densities, the observed lines measure the rate at which the high rotational levels of OH$^+$ and OH are
populated, regardless of the excitation mechanism. Two mechanisms can populate them. In collisional excitation in warm gas, each
collision that reaches a high level is followed by a cascade; in the strong-collision limit the excitation rates follow a Boltzmann
distribution at the kinetic temperature, and the Boltzmann fits of Fig.~\ref{fig:excitation} would measure that temperature. Alternatively, in
formation pumping, the molecules are formed in excited levels by exothermic reactions and cascade to the ground state, as for CH$^+$
in NGC 7027 \citep{Neufeld2021} and CH$^+$ (and probably CH$_3^+$) in the Orion Bar \citep{Zannese2025}; the photon intensities then measure the formation rate and the nascent rotational distribution. In
H2E, the values of $T_{\rm f}$ for the two species are similar to each other and to the temperature of the warm H$_2$ component
(2300--2900\,K), making inelastic collisional excitation in the warm molecular gas a plausible explanation; the higher values in H2W, together
with the OH emission detected up to $N = 29$, would require either substantially hotter gas or formation in highly excited rotational
levels. However, this similarity does not by itself distinguish between the mechanisms, and collisional excitation faces a
difficulty. Because the radiative decay rates exceed the collision rates by many orders of
magnitude, the molecules relax to low $N$ between collisions, so collisional population of $N \approx 20$ requires individual collisions to induce
$\Delta N \approx 20$ and $\Delta E/k \sim 10^4$\,K; such collisions are likely to be less efficient than assumed in the strong-collision
limit. Formation pumping is not subject to this restriction, but the state-to-state rate coefficients computed by
\citet{GomezCarrasco2014} for thermal ${\rm O^+ + H_2 \to OH^+}(v' = 0, N) + {\rm H}$, cascaded as in Fig.~\ref{fig:excitation},
predict ratios of the photon intensities of the $N \to N-1$ transitions, $I_{19}/I_{14} = 0.05$--0.08 and
$I_{22}/I_{14} = 0.004$--0.007, at 3000--5000\,K (5000\,K being the upper limit of their calculations). These are substantially below the ratios observed in H2W,
$0.20 \pm 0.05$ and 0.16 ($I_{19}/I_{14} = 0.31 \pm 0.09$ in H2E). Thus formation pumping by reaction with H$_2$ in its ground
vibrational state ($v = 0$, $J = 0, 1$; the only cases calculated) significantly underpredicts the observed excitation of OH$^+$ above
$N \approx 17$; the calculations do not include rotationally or vibrationally excited H$_2$, and contributions from vibrationally
excited OH$^+$ ($v' = 1$) are not included in the comparison. Rotationally excited H$_2$ may matter: for the H$_2$ level
populations of Sect.~\ref{sec:h2}, $\approx 7$--8\% of the H$_2$ is in levels with $E_J/k > 4500$\,K, whose energy is potentially available
to the reaction. Unless excited H$_2$ or vibrationally excited OH$^+$ contribute
strongly, the highest observed rotational levels require additional energy, irrespective of the excitation mechanism.

The OH in the Crab Nebula differs from the highly excited OH observed with MIRI in other sources. In those sources, OH is
formed in high rotational levels by the photodissociation of H$_2$O, which is predicted to produce OH preferentially in the symmetric
($A'$) $\Lambda$-doublet states \citep[][see also \citealt{Tabone2021}]{Zhou2015}; in the irradiated disk d203-506 the lines from the symmetric states are
stronger than those from the antisymmetric states by a factor $\gtrsim 10$ \citep{Zannese2024}, and toward the protostar
HOPS 370 the antisymmetric states are at least a factor $\sim 10$ less populated \citep{Neufeld2024}. The asymmetry is not always
this large: toward the Class 0 protostar IRAS 16253$-$2429, where the OH is also attributed to H$_2$O photodissociation, $A''/A' \ll 1$
at high $N$ but rises to 0.4--0.5 at $N \lesssim 15$, possibly because other processes contribute at low $N$ \citep{Watson2026}.
The $\Lambda$-doublet ratios observed here, $\approx 0.6$--1.0 at all $N$ including $N \gtrsim 20$, strongly disfavor production of the OH in the knot mainly by H$_2$O
photodissociation (although a minor contribution cannot be excluded), at least if the H$_2$O is rotationally cold, as assumed in the predictions. They are consistent with collisional excitation or with formation pathways that do not produce a pronounced
$\Lambda$-doublet asymmetry, potentially including the dissociative recombination of H$_2$O$^+$ and H$_3$O$^+$.

The OH$^+$ emission also provides a lower limit on the formation rate of OH$^+$ and hence, under explicit assumptions, on the
ionization rate. Every OH$^+$ ion requires one ionization, whether it forms by ${\rm O^+ + H_2}$, ${\rm H_3^+ + O}$,
${\rm H^+ + OH}$ \citep{Hollenbach2012,vanderTak2013} or photoionization of OH \citep{Dodson2018,Harper2019,Hrodmarsson2023}. OH$^+$ is destroyed by reaction with H$_2$ at close to the collision rate \citep{Kovalenko2018,Tran2018}, but the number of
excitations per ion before destruction is uncertain (Appendix~\ref{app:perion}). If each ion is excited at most a few times, the formation rate of
OH$^+$ is at least about a third to a half of the excitation rate. The constraints below depend on this assumed upper limit.
The Boltzmann fits of Fig.~\ref{fig:excitation}, summed over all levels, give OH$^+$ excitation rates of $7.8\times10^8$ (H2W)
and $2.7\times10^9$\,cm$^{-2}$\,s$^{-1}$ (H2E), or $(0.4$--$1.2)\times10^{-9}$\,s$^{-1}$ per H$_2$ molecule for the H$_2$ column
densities of Sect.~\ref{sec:h2} (20--30\% more after correction for extinction). If the OH$^+$ forms within the observed H$_2$, rather
than in a boundary layer, and the ions are produced locally rather than supplied from the adjacent ionized gas, the ionization rate
there must therefore be $\gtrsim (0.15$--$0.6)\times10^{-9}$\,s$^{-1}$ per H$_2$, or $\gtrsim 0.7\times10^{-10}$\,s$^{-1}$
if only the directly measured excitation into $N \ge 14$ is counted. Otherwise, these values measure the rate at which molecular
ions must be supplied to, or produced in, the emitting layer. This lower limit is comparable to, or higher than, the ionization
rate of $1.3\times10^{-10}$\,s$^{-1}$ ($10^7$ times the standard interstellar value) inferred from the ArH$^+$ and far-infrared OH$^+$
emission \citep{Priestley2017}, and above the rate adopted in the models of the H$_2$ emission of knot 51 \citep{Richardson2013}.
If the OH$^+$ is formed by ${\rm O^+ + H_2 \to OH^+ + H}$, with the rate coefficient of $1.4\times10^{-9}$\,cm$^3$\,s$^{-1}$ measured
in a 22-pole ion trap \citep{Kovalenko2018}, the required O$^+$ density in the warm molecular gas, independent of the H$_2$
density, is $\approx 0.1$--0.9\,cm$^{-3}$ (the upper values applying if each ion is excited only once).
Identifying the source of this ionization, whether in situ or by the supply of ions from the adjacent ionized gas, will require
chemical and excitation models of the knot, which we defer to a future paper.

\section{Summary} \label{sec:summary}

\begin{enumerate}
\item Archival JWST/MIRI spectra of knot 1 of \citet{Loh2011} in the Crab Nebula show pure rotational emission from OH$^+$ in
transitions from $N_{\rm u} = 14$ to 22 ($E_{\rm u}/k$ up to 11\,300\,K) and from OH in transitions from $N_{\rm u} = 12$ to
29 ($E_{\rm u}/k$ up to 22\,600\,K). This is the first detection of OH$^+$ at mid-infrared wavelengths.
\item Because the critical densities of the observed OH$^+$ and OH levels exceed $10^{10}$\,cm$^{-3}$, the line intensities measure the
rates at which the high rotational levels of each species are populated, $\sim 10^9$\,cm$^{-2}$\,s$^{-1}$. The rates of
entry into the cascade approximately follow Boltzmann distributions at 2600--4900\,K (with significant deviations in
H2W). The highest OH$^+$ levels are populated faster than predicted for formation by thermal O$^+$ + H$_2$, which, unless
excited reactants contribute strongly, requires an additional source of energy in the warm molecular gas.
\item The intensity ratio of the antisymmetric to the symmetric OH $\Lambda$-doublet components, $A''/A' \approx 0.6$--1.0 at all $N$,
compared with $\ll 1$ at high $N$ where OH is produced by H$_2$O photodissociation, indicates that H$_2$O photodissociation is not the main source
of the excited OH.
\item Since each OH$^+$ ion requires one ionization, the OH$^+$ emission implies an ionization rate of at least
$\sim 10^{-10}$--$10^{-9}$\,s$^{-1}$ per H$_2$, if the OH$^+$ forms in situ within the warm molecular gas and each ion is excited at most a few times.
\end{enumerate}

\begin{acknowledgements}
This work is based on observations made with the NASA/ESA/CSA James Webb Space Telescope. The data were obtained from the Mikulski
Archive for Space Telescopes at the Space Telescope Science Institute, which is operated by the Association of Universities for
Research in Astronomy, Inc., under NASA contract NAS 5-03127 for JWST. These observations are associated with program \#1714 and
can be accessed via doi:10.17909/6264-w578. We are grateful to T.~Temim and the GO 1714
team for designing and obtaining these observations. The archival comparison (Appendix~\ref{app:fluxes}) also uses public MIRI/MRS data from programs including GO 1802 and 5804.
D.A.N.\ was supported by JWST Theory grant JWST-AR-06829, ``Understanding the rich molecular spectra observed with NIRSpec
and MIRI/MRS toward protostellar outflows.'' A.M.J.\ acknowledges support from the Deutsche Forschungsgemeinschaft (DFG)
through Collaborative Research Centre 1601 (project ID 500700252; sub-projects A1, A2, and B2), Germany's Excellence Strategy --
Cluster of Excellence EXC 3037 ``Our Dynamic Universe'' (project ID 533607693), and the Max Planck Society.

Use of generative AI: Anthropic's Claude (Opus 5.5, accessed through Claude Code) was used for data analysis, coding,
generating the figures from the data using Matplotlib, and drafting and revising the manuscript text. The authors take full responsibility for the content of this paper.
We used the JWST pipeline \citep[version 3.0.0;][]{Bushouse2026}, Astropy \citep{Astropy2013,Astropy2018,Astropy2022}, NumPy \citep{Harris2020}, SciPy \citep{Virtanen2020} and Matplotlib \citep{Hunter2007}.
\end{acknowledgements}
\bibliographystyle{aa}
\bibliography{refs}
\begin{appendix}
\twocolumn[{\section{Maps}
Figure~\ref{fig:maps} shows the distributions of the H$_2$, OH, OH$^+$ and ionic emission described in Sect.~\ref{sec:results},
together with the H2W and H2E apertures.\par\vspace{0.5em}
\centering\includegraphics[width=\hsize]{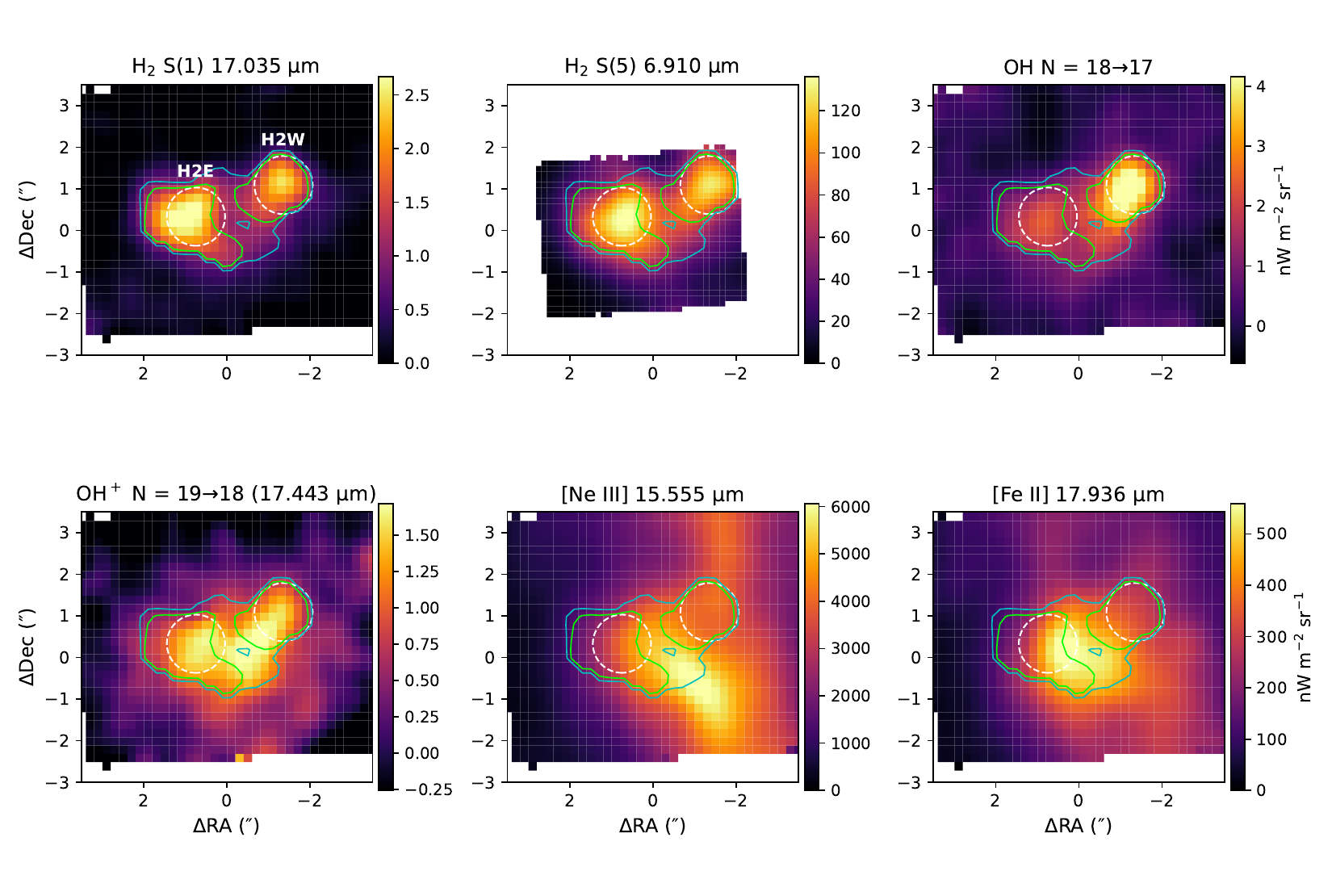}
\figcap{Maps of H$_2$ S(1) 17.035\,$\mu$m and S(5) 6.910\,$\mu$m, OH $N = 18 \to 17$ (sum of the four components), OH$^+$
$N = 19 \to 18$ (17.443\,$\mu$m), [Ne\,{\sc iii}] 15.555\,$\mu$m and [Fe\,{\sc ii}] 17.936\,$\mu$m, in nW\,m$^{-2}$\,sr$^{-1}$, from
cubes convolved to a common resolution of $0\farcs9$ (channel 1 for S(5), channel 3 for the other lines). Contours: H$_2$ S(1) at
$S/N = 5$ (cyan) and 10 (green). Dashed circles: the H2W (right) and H2E (left) apertures, labeled in the first panel. Offsets in arcsec east and north of the target position.}\label{fig:maps}\vspace{1em}}]
\section{Line fluxes} \label{app:fluxes}
Transitions blended with other lines are flagged in Table~\ref{tab:fluxes} and were excluded from the fits in Sect.~\ref{sec:photon}, except
OH$^+$ $N = 15 \to 14$, which overlaps only the OH $N = 13 \to 12$ F$_1f$ component ($+320$\,\kms; both were fitted simultaneously), and OH $N = 18 \to 17$, whose central components lie close to an unidentified feature at 16.017\,$\mu$m; excluding it, or including the
blended OH$^+$ $N = 20 \to 19$ transition, changes the fitted temperatures by $\le 300$\,K. Apart from these two partial blends,
the transitions used in the fits are free of catalogued blends, and an unidentified contaminant is unlikely to enhance several
transitions of both species simultaneously. The H$_2$ S(7) flux, measured with the
neighboring [Mg\,{\sc vii}] 5.503\,$\mu$m line masked, changes by 4--8\% if the line center and width are allowed to vary freely.

The knot in the Crab Nebula appears to be unusual: in a search
of 261 public MIRI/MRS cubes covering 15.4--18.0\,$\mu$m, including deep spectra of 18 protostellar sources and their outflows
(programs GO 1802 and 5804), OH$^+$ is detected securely only in the Crab Nebula, although OH is detected in many of these sources; where OH
is bright, the ratio of the OH$^+$ photon intensity in $N_{\rm u} = 19$--21 to the OH photon intensity in $N_{\rm u} = 16$--18 is
as low as $0.05$--0.1 ($3\sigma$), compared with $\approx 0.3$--0.4 here.

\begin{table}[!ht]
\caption{Line fluxes in the H2W and H2E apertures.}
\label{tab:fluxes}
\centering\scriptsize\setlength{\tabcolsep}{3pt}
\begin{tabular}{llrrcc}
\hline\hline
Species & Transition & $\lambda$ & $E_{\rm u}/k$ & H2W & H2E \\
 & & ($\mu$m) & (K) & \multicolumn{2}{c}{($10^{-20}$\,W\,m$^{-2}$)} \\
\hline
H$_2$ & 0--0 S(1) & 17.035 & 1015 & $5.9 \pm 0.3$ & $8.2 \pm 0.5$ \\
H$_2$ & 0--0 S(2) & 12.279 & 1682 & $13.2 \pm 0.8$ & $16.9 \pm 1.0$ \\
H$_2$ & 0--0 S(3) & 9.665 & 2504 & $86.4 \pm 1.8$ & $107 \pm 3$ \\
H$_2$ & 0--0 S(4) & 8.025 & 3474 & $70.9 \pm 1.9$ & $85.2 \pm 2.2$ \\
H$_2$ & 0--0 S(5) & 6.910 & 4586 & $353 \pm 10$ & $373 \pm 22$ \\
H$_2$ & 0--0 S(6) & 6.109 & 5830 & $132 \pm 4$ & $155 \pm 7$ \\
H$_2$ & 0--0 S(7)$^{\rm a}$ & 5.511 & 7197 & $457 \pm 9$ & $501 \pm 13$ \\
H$_2$ & 0--0 S(8) & 5.053 & 8677 & $138 \pm 3$ & $148 \pm 5$ \\
\hline
OH$^+$ & $N = 12 \to 11$$^{\rm m}$ & 26.243 & 3616 & $14.0 \pm 9.4$ & $18.5 \pm 7.6$ \\
OH$^+$ & $N = 13 \to 12$$^{\rm b}$ & 24.366 & 4206 & \nodata & \nodata \\
OH$^+$ & $N = 14 \to 13$ & 22.770 & 4838 & $16.6 \pm 4.0$ & $12.4 \pm 3.1$ \\
OH$^+$ & $N = 15 \to 14$$^{{\rm l},}$$^{\rm m}$ & 21.397 & 5510 & $2.7 \pm 4.0$ & $9.7 \pm 4.9$ \\
OH$^+$ & $N = 16 \to 15$ & 20.207 & 6222 & $6.0 \pm 1.6$ & $7.6 \pm 2.1$ \\
OH$^+$ & $N = 17 \to 16$ & 19.167 & 6973 & $5.7 \pm 0.6$ & $6.1 \pm 1.3$ \\
OH$^+$ & $N = 18 \to 17$$^{\rm c}$ & 18.252 & 7761 & \nodata & \nodata \\
OH$^+$ & $N = 19 \to 18$ & 17.443 & 8585 & $4.0 \pm 0.5$ & $5.0 \pm 0.8$ \\
OH$^+$ & $N = 20 \to 19$$^{\rm d}$ & 16.725 & 9446 & $3.8 \pm 0.5$ & $2.4 \pm 0.6$ \\
OH$^+$ & $N = 21 \to 20$$^{\rm n}$ & 16.085 & 10\,340 & $3.2 \pm 0.5$ & $2.2 \pm 1.1$ \\
OH$^+$ & $N = 22 \to 21$$^{\rm n}$ & 15.513 & 11\,267 & $3.7 \pm 0.5$ & $1.3 \pm 2.0$ \\
OH$^+$ & $N = 23 \to 22$$^{\rm m}$ & 15.000 & 12\,226 & $1.1 \pm 0.6$ & $0.4 \pm 0.7$ \\
OH$^+$ & $N = 24 \to 23$$^{\rm m}$ & 14.541 & 13\,216 & $-0.6 \pm 0.9$ & $-0.2 \pm 0.7$ \\
OH$^+$ & $N = 25 \to 24$$^{\rm m}$ & 14.129 & 14\,234 & $-0.3 \pm 0.8$ & $-0.7 \pm 0.9$ \\
OH$^+$ & $N = 26 \to 25$$^{\rm m}$ & 13.760 & 15\,279 & $-0.3 \pm 0.3$ & $0.3 \pm 0.3$ \\
\hline
OH & $N = 12 \to 11$ & 23.161 & 4792 & $37.6 \pm 7.9$ & $39.7 \pm 8.9$ \\
OH & $N = 13 \to 12$$^{\rm e}$ & 21.489 & 5509 & $27.7 \pm 4.3$ & $19.6 \pm 4.4$ \\
OH & $N = 14 \to 13$ & 20.064 & 6273 & $24.1 \pm 4.1$ & $17.5 \pm 4.7$ \\
OH & $N = 15 \to 14$ & 18.838 & 7083 & $21.0 \pm 3.0$ & $14.7 \pm 2.3$ \\
OH & $N = 16 \to 15$ & 17.773 & 7937 & $16.2 \pm 2.5$ & $10.9 \pm 2.1$ \\
OH & $N = 17 \to 16$$^{\rm f}$ & 16.840 & 8835 & $13.1 \pm 0.7$ & $6.9 \pm 1.1$ \\
OH & $N = 18 \to 17$$^{\rm g}$ & 16.019 & 9776 & $10.5 \pm 0.4$ & $6.2 \pm 0.7$ \\
OH & $N = 19 \to 18$ & 15.292 & 10\,759 & $9.6 \pm 1.1$ & $6.5 \pm 1.0$ \\
OH & $N = 20 \to 19$ & 14.644 & 11\,782 & $7.3 \pm 0.9$ & $5.3 \pm 1.0$ \\
OH & $N = 21 \to 20$ & 14.064 & 12\,844 & $7.6 \pm 1.0$ & $3.8 \pm 1.1$ \\
OH & $N = 22 \to 21$$^{\rm n}$ & 13.544 & 13\,945 & $4.2 \pm 0.8$ & $1.0 \pm 0.9$ \\
OH & $N = 23 \to 22$$^{{\rm h},}$$^{\rm n}$ & 13.075 & 15\,082 & $3.8 \pm 0.6$ & $-1.9 \pm 1.7$ \\
OH & $N = 24 \to 23$$^{\rm n}$ & 12.652 & 16\,255 & $4.5 \pm 0.8$ & $1.8 \pm 0.9$ \\
OH & $N = 25 \to 24$$^{\rm i}$ & 12.268 & 17\,462 & $16.0 \pm 3.5$ & $25.9 \pm 5.0$ \\
OH & $N = 26 \to 25$$^{\rm n}$ & 11.921 & 18\,702 & $3.9 \pm 0.7$ & $1.1 \pm 1.0$ \\
OH & $N = 27 \to 26$$^{\rm j}$ & 11.605 & 19\,973 & \nodata & \nodata \\
OH & $N = 28 \to 27$$^{{\rm k},}$$^{\rm m}$ & 11.318 & 21\,274 & $0.4 \pm 1.0$ & $3.5 \pm 1.2$ \\
OH & $N = 29 \to 28$$^{\rm n}$ & 11.056 & 22\,604 & $3.4 \pm 0.6$ & $0.9 \pm 1.2$ \\
OH & $N = 30 \to 29$$^{\rm m}$ & 10.819 & 23\,961 & $0.3 \pm 0.9$ & $1.0 \pm 1.0$ \\
\hline
\end{tabular}
\tablefoot{Observed fluxes (not corrected for extinction) with $1\sigma$ uncertainties, in circular apertures of radius $0\farcs7$ (solid angle $3.6\times10^{-11}$\,sr). OH$^+$: partially resolved fine-structure triplet at the H$_2$ velocity, wavelength of the triplet centroid. In H2W, $1\sigma \approx 0.5\times10^{-20}$\,W\,m$^{-2}$ at 15.5--19.2\,$\mu$m, rising to $(1.6$--$4)\times10^{-20}$\,W\,m$^{-2}$ at 20--23\,$\mu$m. OH: sum of the four fine-structure and $\Lambda$-doublet components of each $N$, mean wavelength; $E_{\rm u}/k$ is the degeneracy-weighted mean of the sublevels of $N_{\rm u}$. $^{\rm a}$Blended with [Mg\,{\sc vii}] 5.503\,$\mu$m; $^{\rm b}$Blended with [Ne\,{\sc v}] 24.318\,$\mu$m; not measured; $^{\rm c}$Blended with [Ni\,{\sc ii}] 18.241\,$\mu$m; not measured; $^{\rm d}$Blended with [Ni\,{\sc v}] 16.670\,$\mu$m; $^{\rm e}$Blended with OH$^+$ $N = 15 \to 14$; $^{\rm f}$Blended with H\,{\sc i} 12--9; $^{\rm g}$Blended with an unidentified feature at 16.017\,$\mu$m; $^{\rm h}$Blended with [Ar\,{\sc v}] 13.102\,$\mu$m; $^{\rm i}$Blended with H$_2$ S(2); $^{\rm j}$Component fit degenerate; not measured; $^{\rm k}$Blended with H\,{\sc i} 9--7 and [Ni\,{\sc i}] 11.308\,$\mu$m; $^{\rm l}$Overlaps the OH $N = 13 \to 12$ F$_1f$ component; fitted simultaneously. $^{\rm m}$Not detected at $3\sigma$ in either aperture; $^{\rm n}$Not detected at $3\sigma$ in H2E. Wavelengths from the level energies of the MoLLIST line lists \citep{Bernath2020} for OH$^+$ \citep{Hodges2017,Hodges2018} and OH \citep{Brooke2016}.}
\end{table}

\twocolumn[{\section{H$_2$ rotational diagrams}\label{app:h2}
Figure~\ref{fig:h2} shows the two-component non-LTE fits to the H$_2$ rotational diagrams described in Sect.~\ref{sec:h2}. The H$_2$ S(1)--S(8) lines (Table~\ref{tab:fluxes}) were fitted with two components at a common H$_2$ density, each with its own
temperature and column density, using the non-LTE level populations computed by \citet{Neufeld2026c} for collisions with H$_2$, with
an ortho-to-para ratio of 3 (\citealt{Loh2012} measured $3.0 \pm 0.5$ for this knot and a weighted mean of 2.5 for the
knots in their sample), and with foreground extinction described by the KP5 extinction curve of \citet{Pontoppidan2024},
with $A_V$ as a free parameter. A 10\% systematic uncertainty was added in quadrature to each flux. The fits are shown for
$n({\rm H_2}) = 10^4$, $10^5$ and $10^6$\,cm$^{-3}$. At $10^5$ and $10^6$\,cm$^{-3}$ the fits are good ($\chi^2 = 0.5$--1.0 for 3
degrees of freedom). They have a cool component at 960--1080\,K and a warm component at 2850--2900\,K ($10^5$\,cm$^{-3}$) or 2300\,K
($10^6$\,cm$^{-3}$) that contains 23--32\% of the total column density, which is $1.8\times10^{18}$ (H2W) or
$2.2\times10^{18}$\,cm$^{-2}$ (H2E); the fitted $A_V$ is 2.5--3.3. At $10^4$\,cm$^{-3}$ the warm component reaches the upper
temperature limit of the calculations (3980\,K) and the S(8) line is underpredicted ($\chi^2 = 5.5$--6.5).\par\vspace{0.5em}
\centering\includegraphics[width=\hsize]{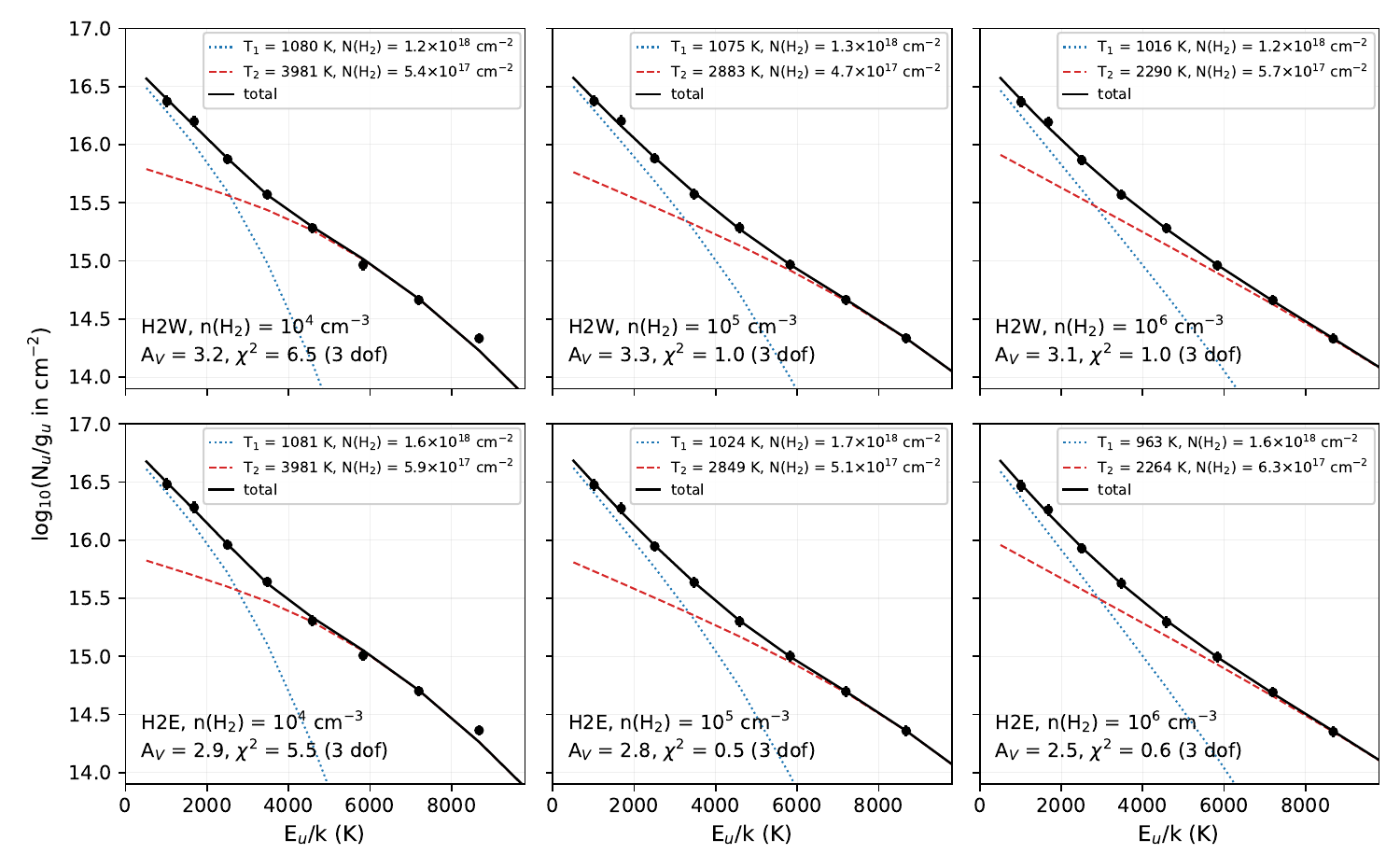}
\figcap{Extinction-corrected H$_2$ $v = 0$ rotational diagrams of H2W (top) and H2E (bottom) with the best-fit two-component non-LTE
models for $n({\rm H_2}) = 10^4$, $10^5$ and $10^6$\,cm$^{-3}$ (left to right). In each panel the data are corrected with the $A_V$ of
that fit (KP5 extinction curve); dotted and dashed lines: the cool and warm components, with their temperatures and column densities
(cm$^{-2}$); solid: their sum. The fitted $A_V$ and $\chi^2$ (3 degrees of freedom) are given in each panel.}\label{fig:h2}\vspace{1em}}]
\section{Photon intensities}\label{app:photon}
\begin{figure*}[!ht]
\centering\includegraphics[width=0.72\hsize]{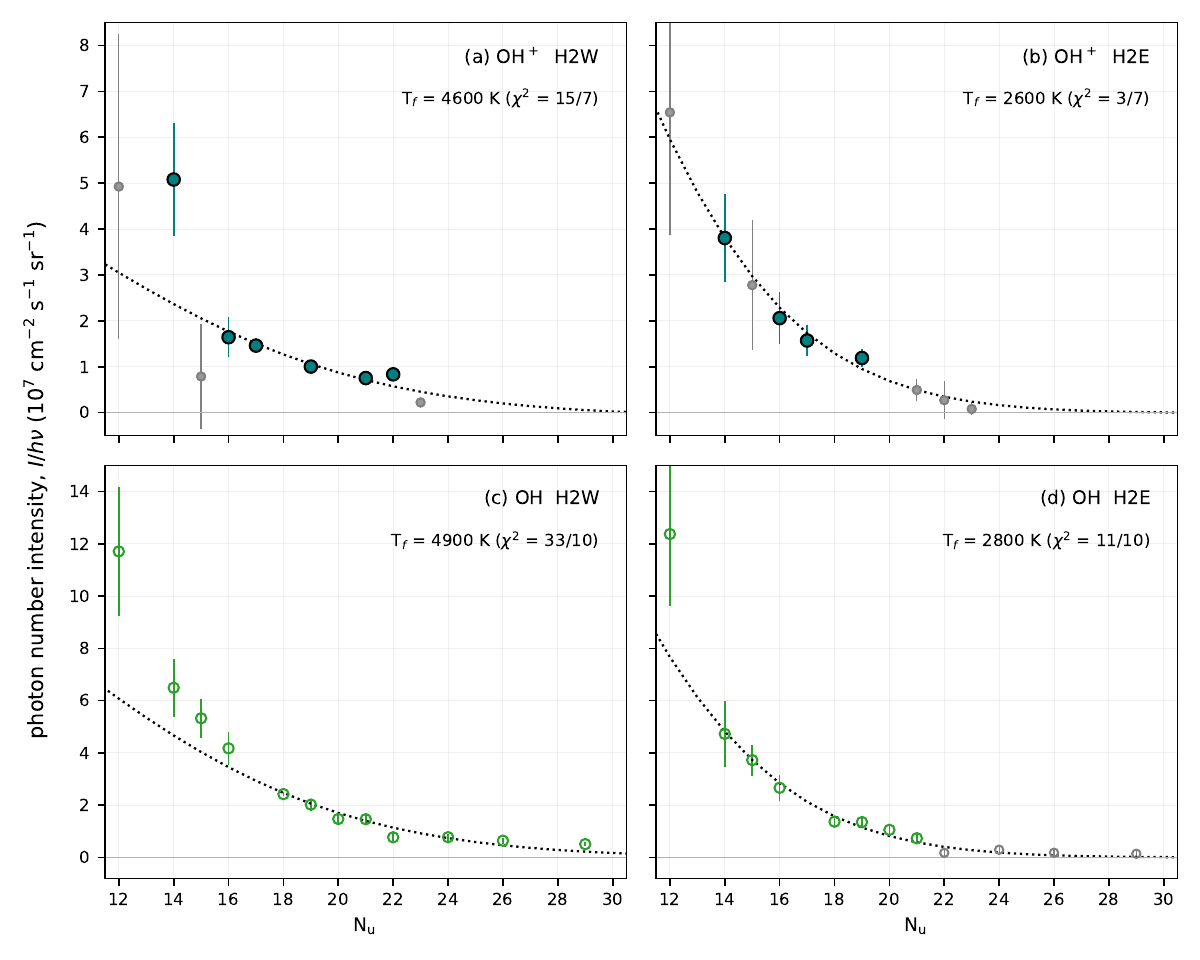}
\caption{Integrated photon number intensities, $I/h\nu$, of the OH$^+$ (top) and OH (bottom) transitions, summed over the components of each $N_{\rm u}$, for H2W
(left) and H2E (right), not corrected for extinction (multiply by $4\pi$ for the rates quoted in the text). Gray: $S/N < 3$. Dotted: the photon intensities predicted for a radiative
cascade fed at rates that follow a Boltzmann distribution at the best-fit temperature $T_{\rm f}$.
Transitions blended with other lines are omitted.}
\label{fig:excitation}
\end{figure*}

Figure~\ref{fig:excitation} shows the integrated photon number intensities, $I/h\nu$, of the OH$^+$ and OH transitions and the Boltzmann fits discussed in
Sect.~\ref{sec:photon}. We do not correct the photon intensities in Fig.~\ref{fig:excitation}, or the ratios
discussed in Sect.~\ref{sec:discussion}, for extinction. The correction varies by $\lesssim 13\%$ between 13 and 23\,$\mu$m. It varies by 15--21\% between 11 and 23\,$\mu$m
(factors of 1.35--1.49 at 11.06\,$\mu$m and 1.17--1.23 at 23\,$\mu$m for the fitted $A_V$), which affects only the highest-$N$ OH
transitions. The correction therefore has little effect on the fitted temperatures and ratios.

Conventional rotational diagrams, with upper-level column densities $N_{\rm u} = 4\pi I/(h\nu A)$ ($A$ values for OH$^+$ calculated using the
dipole moment from \citealt{Werner1983}, and for OH from \citealt{Brooke2016}), give rotational temperatures of $2200 \pm 300$\,K
(H2W) and $1600 \pm 150$\,K (H2E) for OH$^+$, and $2900 \pm 300$\,K and $1800 \pm 150$\,K for OH (with strong curvature for OH in
H2W). They are lower than $T_{\rm f}$ because, in a radiative cascade, the population of level $N$ is the rate of excitation into
levels $\ge N$ divided by $A$ for the $N \to N-1$ transition. Since this coefficient increases steeply with $N$, the resulting rotational temperatures are not representative of the gas temperature.
\section{Excitations per OH$^+$ ion}\label{app:perion}
Calculations at 5--300\,K show that
reactive collisions of OH$^+$ with H$_2$ outnumber inelastic ones by an order of magnitude \citep{PirlotJankowiak2025}. If this also holds
at the higher temperatures of the knot, each ion undergoes at most about one inelastic collision with H$_2$ before it is destroyed.
Collisions with H atoms and, in particular, electrons could add more: the electron density may be high in this strongly irradiated
gas, and the electron-impact rate coefficients of \citet{Hamilton2018} (see also \citealt{vanderTak2013}) indicate that this process can be important, although they
extend only to $N = 11$. The number of excitations per ion before destruction is therefore uncertain, although electron collisions favor $\Delta N = \pm1$ \citep{Hamilton2018}
and so affect the directly measured excitation into $N \ge 14$ much less. Dissociative recombination, which may compete with
the reaction with H$_2$ at high electron fractions, would only shorten the lifetimes of the ions, thereby reducing the number of
excitations per ion.
\end{appendix}
\end{document}